\documentclass[letter]{aa}

\usepackage{natbib}
\usepackage{graphicx}
\usepackage{txfonts}
\usepackage{lipsum}
\usepackage{subcaption}
\usepackage{lscape}
\usepackage{placeins}
\begin{document}

%%%%%%%%%%%%%%%%%%%%%%%%%%%%%%%%%%%%%%%%
% if you use custom commands in your title,
% ensure to check your title when submitting!
%%%%%%%%%%%%%%%%%%%%%%%%%%%%%%%%%%%%%%%%
   \title{A third flare from AT~2021aeuk: brighter, longer, final?}

%%%%%%%%%%%%%%%%%%%%%%%%%%%%%%%%%%%%%%%%
% Please separate each author with the \and command
%
% Use the \corrauth to provide the corresponding
% author address. It will be automatically inserted as 
% footnote in the PDF output.
%
% Please DO NOT include ORCIDs next to author names.
% Instead, please provide an active address for each coauthor:
% it will be automatically extracted by EDPS editorial system, 
% and co-authors will be be able to authenticate their ORCID.
%
% Only authenticated ORCIDs will be taken into account.
% ORCIDs included here will be removed.
%%%%%%%%%%%%%%%%%%%%%%%%%%%%%%%%%%%%%%%%

   \author{E. Concepción\inst{1}\corrauth{eduardo.concepcion@ung.si}        
        \and J. Majumdar\inst{2}
        \and T. Petrushevska \inst{1}
        \and P. J. Pessi\inst{3}
        \and M. Gromadzki\inst{2}
        \and {\L}. Wyrzykowski\inst{2,3,4}\email{lw@astrouw.edu.pl}
        \and T. Jankovič\inst{1}
        \and P.~J.~Miko{\l}ajczyk\inst{3}\email{przemek.j.mikolajczyk@gmail.com}
        \and G. Damljanovic\inst{5}
        \and S. Fişek\inst{6,7}
        \and F. Genç\inst{6}
        \and A. Popowicz\inst{8}
        \and A. J. Pucek\inst{2}
        \and M. Stojanovic\inst{5}
        \and Y. Stsefanenka\inst{9}
        }

   \institute{\centering\textit{(Affiliations can be found after the references)}}

  % \date{Received September 30, 20XX}

% \abstract{}{}{}{}{}
% 5 {} token are mandatory
 
  \abstract
  % context heading (optional)
  % {} leave it empty if necessary  
   {AT~2021aeuk was identified as a repeating nuclear transient, % showing subsequent flares in 2019 and 2023. 
   its third flare is currently ongoing. }
  % aims heading (mandatory)
   {We aim at comparing the ongoing flare with the previous ones in the context of repeating nuclear flares.} 
  % methods heading (mandatory)
   {We present an analysis of multiband data of the new flare as well as Gaia DR4 data covering the first flare and its precursor. We study the colour evolution, timescales and characteristics of the transient in the context of reported relations for repeating events.}
  % results heading (mandatory)
   {We estimate the new flare to be near peak. The flare is significantly brighter and longer than the previous ones. It shows a bump in its rise that shows similarities with the first flare's precursor. Its regular recurrence time and average rise time align it with the estimated relations. It shows a similar correlation between timescales and black hole mass as other repeating TDE candidates.}
  % conclusions heading (optional), leave it empty if necessary
   {We strongly encourage %photometric and spectroscopic follow-up of this object, as it is becoming observable. These observations 
   continued monitoring and analysis of this remarkable event as it %will help study the nature of this object and constrain the parameters of this flare.
   could help understand the true nature of repeating flares. If this flare is not the last one, given the calculated recurrence time, a fourth flare will appear in July 2030.}


   \maketitle
   \nolinenumbers

%%%%%%%%%%%%%%%%%%%%%%%%%%%%%%%%%%%%%%%%%%%%%%%%%%%%%%%%%%%%%%
\section{Introduction}
Transients in the nuclei of galaxies, known as nuclear transients (NTs), have attracted increasing attention as probes of the supermassive black holes (SMBHs) that reside there. One of the most studied classes are tidal disruption events (TDEs), in which a star that passes within the tidal radius of an SMBH is torn apart and part of its debris is accreted \citep[see][for a review]{Gezari2021}. Optical TDE light curves typically rise over weeks and decline over months. The decline was originally predicted to follow the mass fallback rate, $t^{-5/3}$ \citep{Rees1988}, although observed light curves show a range of decline rates. Their emission is characterised by blue $g-r$ colours with little evolution, reflecting nearly constant blackbody temperatures of the order of $10^{4}$\,K \citep{vanVelzen2021, Hammerstein2023}. 
If the star is only partially disrupted and its surviving core is on a bound orbit, it can return to pericentre, producing a sequence of flares known as a repeating partial TDE \citep{Guillochon2013}. 

The number of repeating TDE candidates has grown rapidly in recent years \citep[with recurrence times that range from weeks to decades,][]{Arcavi2026}, enabling the search for empirical relations between the flare properties and the SMBH. Across quasi-periodic eruptions (QPEs) and repeating NTs, the recurrence time scales almost linearly with the flare rise time, while its correlation with the SMBH mass is weaker and shows a large scatter \citep{Huang2026}. The recurrence time can also change from one cycle to the next. In AGN hosts, the drag that the star experiences as it crosses the accretion disc can also shrink its orbit, explaining its period decay \citep[e.g. ASASSN-14ko,][]{Linial2024}. Many TDEs, and in particular repeating ones, also show an early bump, or precursor, before the main peak of the light curve, with the time between the precursor and the main peak correlating with the SMBH mass at a significance of 3.7$\sigma$ \citep{Veres2026}. This has been interpreted as the debris colliding with a pre-existing accretion disc or with material left over from an earlier disruption. Hydrodynamical simulations of TDEs in AGN discs indeed produce a precursor from the early collision of the debris with the disc \citep{Zhang2025}.

AT~2021aeuk (ZTF18aanlzzf) was first reported in Nov 2021 \citep{disc_astronote}.  
Its host is a narrow-line Seyfert 1 galaxy at $z=0.234$ that shows \ion{He}{ii} and Bowen fluorescence lines in archival spectra obtained before the outbursts \citep{Bao2024, Sun_et_al}. 
\citet{Bao2024} identified three flares between 2018 and 2023, and found that a TDE and enhanced AGN accretion could explain the observations. \citet{Sun_et_al} instead found two main flares: one peaking in 2019, preceded by a precursor in 2018, whose peak luminosity was about 20\% of that of the first flare; and the other peaking in 2023, about 2.9 years apart. Both flares rise with a similar Gaussian profile and decline more steeply than $t^{-5/3}$. The second flare is accompanied by a dip in the X-ray emission and a new broad component of the Balmer lines. \citet{Sun_et_al} interpreted AT~2021aeuk as a repeating partial TDE in which the returning debris stream collides with the inner accretion disc. Its precursor is the most luminous in the compilation of \citet{Veres2026}, and its ratio of main-flare to precursor duration is comparable to that found in the simulations of \citet{Zhang2025}. The SMBH mass estimates range from $\log(M_\mathrm{BH}/M_\odot)\approx6.9$ to 7.5, depending on the emission line and calibration used \citep{Foschini2015,Bao2024,Sun_et_al}.

A new optical flare of AT~2021aeuk was reported in 2026 \citep{Wang_astronote2026}, in close agreement with previous predictions, which estimated the next flare to occur in Sep--Oct 2026 \citep[][respectively]{Sun_et_al,2026A&A...710A.247Q}. In this Letter we present multi-band photometric follow-up of the new flare. The rise started in Apr 2026. By late Sep the flux above the quiescent level in the ATLAS $o$ band was about three times the peak of the 2019 flare, making it the most luminous optical episode so far and reversing the dimming from the first to the second flare that had placed AT~2021aeuk among the candidates with progressively fainter outbursts \citep{Bandopadhyay2026}. In late Oct 2026 the source was still brightening in the redder bands, while the $g$ band was leveling off. We compare the timescales and colours of the three flares, characterise the precursor of the first flare with \textit{Gaia} DR4 data, and discuss them in the context of the relations described above.  Monitoring was interrupted in late Oct 2026 by the seasonal conjunction of AT~2021aeuk with the Sun, before the peak could be observed; the source becomes observable again in the morning sky from Dec 2026, with conditions improving into early 2027. We encourage multi-wavelength follow-up to put in context the brightest flare of this source.

\section{Observations} 
\begin{figure}
    \centering
    \includegraphics[scale=0.5]{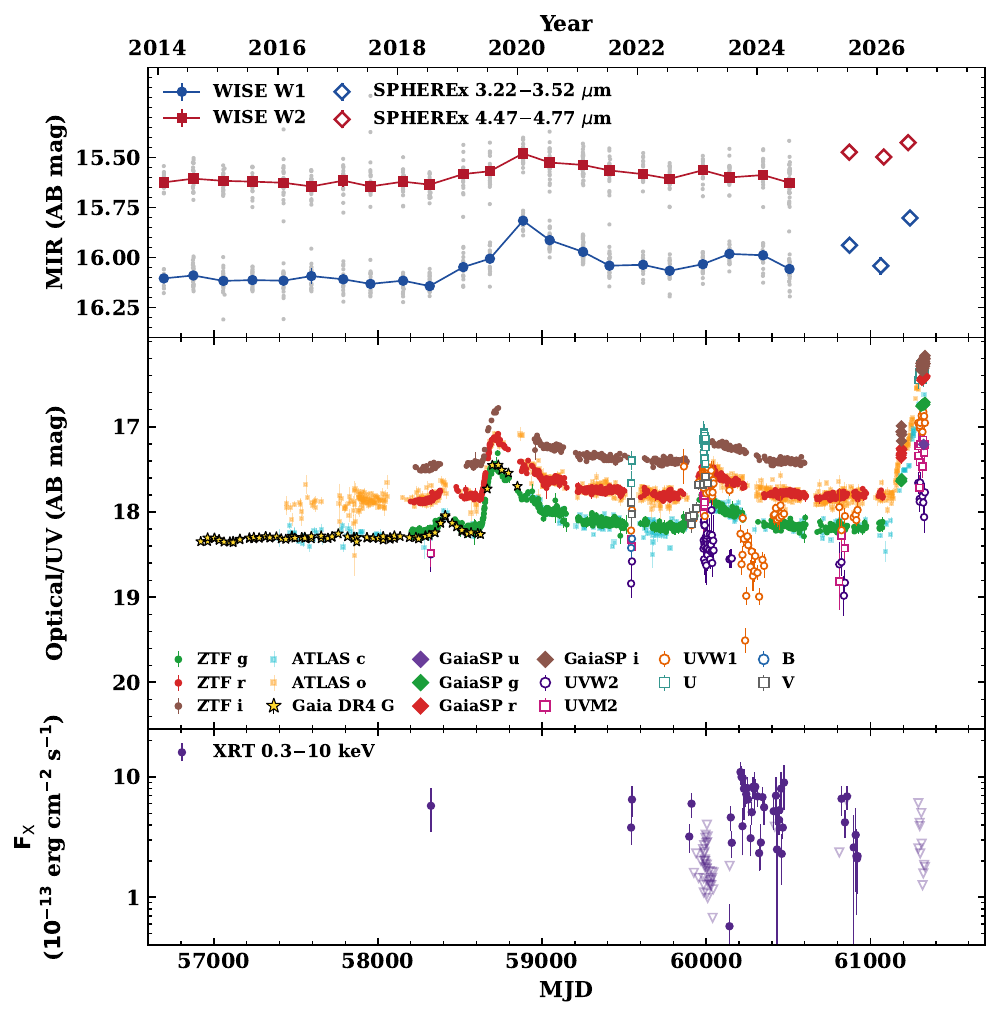}
    \caption{Multiwavelength lightcurve of AT2021aeuk, including all the data described in Section \ref{app:observations}}
    \label{fig:flares_aligned}
\end{figure}

We present multi-band data gathered utilizing the telescope-network available through the Black Hole Target and Observation Manager \citep[BHTOM\footnote{New and archival observations of AT~2021aeuk can be found at \url{https://bhtom.space/public/targets/AT2021aeuk}.};][]{2024lsstWyrzykowski, 2025RMxACMikolajczyk}, including publicly available observations from the Asteroid Terrestrial-impact Last Alert System \citep[ATLAS;][]{2018PASP..130f4505T,2020PASP..132h5002S}, and archival observations obtained by the Zwicky Transient Facility \citep[ZTF;][]{2019PASP..131a8002B,2019PASP..131g8001G,2019PASP..131a8003M}. These were used to perform pseudo-host-subtraction of the new $gri$ observations and obtain pseudo-bolometric light curves that we used to calculate characteristic timescales (see Appx~\ref{app:observations} for details). The light curves are shown in Fig.~\ref{fig:flares_aligned}.

\section{Analysis and results}
Our observations sample two portions of the flare, one during the rise (MJD 61187-61190) and one we assume to be near peak (MJD 61307-61333), after which the object was not observable. These allow for an estimation of the rise time as well as a comparison of the colours at these phases with those of the other flares. For the spectral and X-ray properties of the first two flares we refer to \citet{Bao2024} and \citet{Sun_et_al}. Here, we adopt the interpretation that the 2018 flare represents a precursor event.

\subsection{Colour evolution}
No public ZTF data are available for the ongoing event, so the $g-r$ colour evolution cannot be traced in the same way as for the previous flares. The first and second flares exhibit a similar colour evolution (see Fig.~\ref{fig:g-r colour}). The object becomes redder prior to peak before slowly turning to bluer values during its decay, but retaining mostly positive $g-r$ colours, most noticeable in the first flare given the better coverage of the rise. Although the sparse coverage of the third flare prevents direct comparison, the latest data matches the findings of \cite{Sun_et_al} for the first flare: the object approaches a plateau in the $g$ band, while still increasing in the $r$ and $i$ bands, thus becoming redder. We interpret this as an indication that the flare is indeed reaching its peak. If the behaviour follows that of the previous flares, we expect the colour to slowly turn bluer as the flare begins its decay. 

\subsection{Timescales and light-curve shape parameters}
We obtained a pseudobolometric lightcurve using the optical data and performed a fit as described in
Appx~\ref{sec:modeling}. We explored two approaches, one fixing the last peak at the date of last observation (MJD 61333) and one allowing the peak to occur within 50 days of this date. Quoted values refer to this case unless stated otherwise, as the model preferred this latter approach.

The recurrence time is very regular, with a rest-frame separation between peaks of about three years (Table~\ref{tab:timescales}); the peak assumption changes it by only a few tens of days. The first two flares have similar rise times (the second is less well constrained owing to sparser coverage), while the third rises $\sim$74 rest-frame days longer than the previous ones. The decay indices are $\alpha_1 = -4.0^{+1.2}_{-1.3}$ and $\alpha_2 = -2.6^{+2.0}_{-1.3}$. These are somewhat steeper than in earlier studies, but they suffer a significant degeneracy with the softening time, as well as large uncertainties. Nonetheless, there is agreement on the second flare having a smaller index. The rise slopes are $0.036^{+0.006}_{-0.005}$, $0.014^{+0.024}_{-0.007}$ and $0.027^{+0.004}_{-0.004}$ for the first, second and third flare, respectively. Fixing the third peak at the last observation raises the latter to $0.032^{+0.005}_{-0.004}$, closer to the first flare.

\citet{Huang2026} found a tight correlation among recurring nuclear flares between rise and recurrence time:
\begin{equation}
\log\left(\frac{t_{\mathrm{rec}}}{\mathrm{ks}}\right) =
(1.03 \pm 0.12) + (1.00 \pm 0.07)\,
\log\left(\frac{t_{\mathrm{rise}}}{\mathrm{ks}}\right).
\label{eq:scaling}
\end{equation}
AT~2021aeuk, excluded from their regressions because it had only two outbursts at the time, has a regular recurrence time but varying rise times. The mean rise time ($\sim$58 days) gives
$\log(t_{\rm rec}/\mathrm{ks}) = 4.73 \pm 0.29$, in agreement
($\sim$0.8$\sigma$) with the observed value of $4.96 \pm 0.01$
($t_{\rm rec}\sim1065$ days). Placed among the QPEs, repeating TDE candidates and other repeating NTs of \citet{Huang2026}, AT~2021aeuk follows the rise--recurrence relation well, clustering with the TDE candidates at longer timescales (Fig.~\ref{fig:recurrence_relations}). It lies notably above the weaker relations with SMBH mass, again closer to the TDE candidates.

\subsection{Precursors}
\label{sec:precursors}
The precursor of the first flare \citep{Sun_et_al} is covered mainly by \textit{Gaia} and ATLAS (Fig.~\ref{fig:precursor2019}). The brightest \textit{Gaia} transit, on 2018 Oct 18, is 26\% above the quiescent $G$-band
flux, and the excess decreases over the following four months. \textit{Gaia} did not observe the source between 2018 Aug 17 and Oct 18, and ZTF provides no observations at the end of Sep 2018, so the rise of the precursor is poorly constrained.
A joint fit of the precursor and the first flare (see Appx~\ref{sec:precursor_modeling})
places the precursor peak at MJD $58407^{+4}_{-6}$ (2018 Oct 15), with rise and decay widths of $\sigma_\mathrm{rise}=41^{+4}_{-3}$ and $\sigma_\mathrm{decay}=92^{+9}_{-4}$ days and a $G$-band amplitude $0.16^{+0.01}_{-0.04}$ times that of the following flare. A profile with independent widths is preferred over a symmetric one ($\Delta\mathrm{BIC}=72$). The delay between the precursor and the flare peak (MJD 58701.5) is $239\pm4$ rest-frame days (212 days for a symmetric precursor).

The precursor is broad, with a FWHM of 157 days compared with 200 days for the first flare, and it decays more slowly than it rises. Its decay-to-rise ratio is 2.2 versus 4.5 for the flare, which would make it more symmetric than the flare. This depends on the adopted quiescent level, however. Considering the flux observed on 2024--2025 as quiescence, the precursor rise becomes steeper ($\sigma_\mathrm{rise}=14$ days, ratio of 6.3 6.3 against
4.8 for the flare), and the delay changes to 264 rest-frame days (217 if symmetric). %Only the delay is therefore robust: 210--265 rest-frame days across all fits.
The flux also did not return to quiescence between the precursor and the flare: the \textit{Gaia} $G$ flux between 2019 March and May stayed 4--6\% above the quiescent level, with each transit about
$3\sigma$ above it.

Contrary to the second flare, 
the rise of the third flare does exhibit a similar early feature
(Fig.~\ref{fig:rise_comparison}), but now attached to the main rise. In the $o$ and $c$ data, a single Gaussian rise is strongly disfavoured compared with a rise plus a bump ($\Delta\mathrm{BIC}=151$; %195 using only 2025 data as quiescence). 
The bump peaks on MJD $61192.5^{+1.3}_{-1.5}$ (2026 June 1) with a FWHM of $50\pm3$ days. Its amplitude in the $o$ band is at most 16\% of that of the main rise, similar to the ratio for the first precursor, although it is about three times brighter in absolute terms and about half as bright as the 2019 flare. The bump therefore precedes the main peak by at least 114 rest-frame days, a lower limit set by the last observation.

\subsection{\textit{Gaia} astrometry of the first flare}
\label{sec:astrometry}
\begin{figure}[!h]
    \centering
    \includegraphics[scale=0.8]{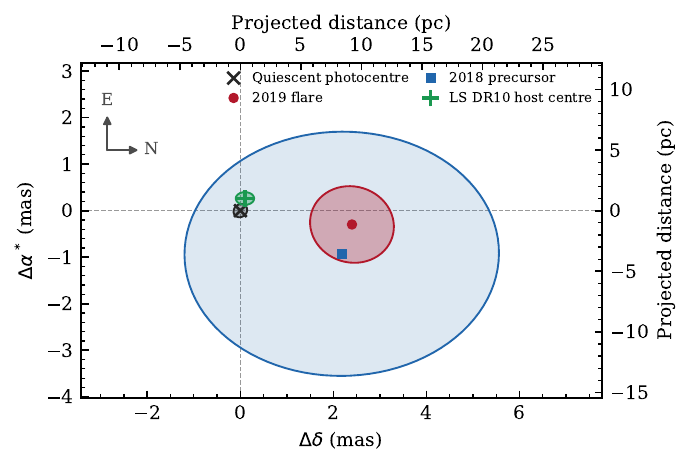}
        \caption{\textit{Gaia} DR4 astrometry of AT~2021aeuk. Offsets are relative to the quiescent photocentre (cross, dashed lines). The shaded regions are the 68\% joint confidence regions of the quiescent photocentre (grey), of the 2019 flare (red) and of the 2018 precursor (blue), fitted as two separate offsets in Eq.~(\ref{eq:astrometry}).}
        \label{fig:gaia_astrometry}
\end{figure}

Using the available astrometric data from \textit{Gaia} DR4, we compare the positions of the first flare and its precursor to the cataloged host centre (see Appx~\ref{app:astrometry}). Figure~\ref{fig:gaia_astrometry} shows that the flaring light is displaced from the quiescent photocentre by $|\boldsymbol{d}|=2.28\pm0.58$\,mas towards position angle 349\degr\ ($d_{\alpha*}=-0.42$, $d_\delta=2.24$\,mas) or $8.8\pm2.2$\,pc at $z=0.2336$\footnote{Using \citet{2020A&A...641A...6P} cosmology.}. Fitting the 2018 precursor and the 2019 flare with separate offsets gives $2.42\pm0.60$ mas at 353\degr\ ($9.3\pm2.3$\,pc) for the 2019 flare and $2.4\pm2.2$ mas at 337\degr\ for the precursor, so the precursor light lies in the same direction but is poorly constrained. The reference point is the photocentre of the quiescent source, which includes the host galaxy within the Gaia window. The Legacy Survey DR10 \citep{2019AJ....157..168D} centre of the host lies 0.3 mas from the quiescent photocentre and 2.4 mas from the 2019 flare.

\section{Discussion and conclusions}  
We presented an analysis of photometric data of the ongoing third flare of the repeating nuclear transient AT~2021aeuk. The $g-r$ colour evolution of the ongoing event is similar to the previous two: the $g$ band plateaus and the source reddens during the rise. If the new detections obtained once the target becomes visible again are past peak, they should gradually become bluer, as before. We interpret the observed color evolution as a sign that the ongoing flare was indeed near peak and that the new observations may cover the beginning of the decay. The lack of X-ray detections is consistent with the second flare, whose X-ray emission showed a strong, delayed anticorrelation with the optical. If the third flare follows it, the X-rays should reach a minimum about 40 days after peak and then recover. New infrared data from SPHEREx \citep{2026ApJ...999..139B} should be available in Jan--Feb 2027. These will also help compare the delay and amplitude of the infrared flare with those of the previous flares.
The regular recurrence and similar colour evolution of the three flares suggest a common origin. In the repeating partial TDE scenario, shocks from collisions between returning stellar debris and the AGN disc power the optical flares \citep{Sun_et_al}. A sufficiently dense stream could penetrate the disc, dissipating a small fraction of its kinetic energy during the first collision (the precursor) and most of the remainder during the second (the main flare). Differences in flare amplitudes and rise times could reflect variations in mass loss between successive pericentre passages. Tidal spin-up can enhance subsequent mass loss, whereas adiabatic adjustment to mass stripping can increase the stellar mean density, reducing susceptibility to disruption \citep{Bandopadhyay2025,Bandopadhyay2026}. Whether these competing effects can reproduce the observed non-monotonic flare amplitudes remains unclear. Similar behaviour was observed in ASASSN-14ko, for which \citet{Payne2023} suggested stochastic variations in mass loss between encounters. Variations in the stream–disc interaction geometry could also affect the observed flare amplitudes, given the highly anisotropic radiation found in recent radiation-MHD simulations \citep{Tripto_2026}. The substantially brighter and more slowly rising third flare could indicate that the star lost most, if not all, of its remaining mass. If the star survived and the recurrence time remains unchanged, a fourth flare would be expected in July 2030.

Regarding the precursor, the time difference between its peak and the first flare does not fit the strict recurrence time of the other flares. The flux also did not return to quiescence between the precursor and the first flare, which suggests that the two may be phases of a single event rather than separate episodes. The bump on the third flare has a similar relative amplitude (at most 16\% of the main rise), but embedded in the rise rather than detached from it. Again, this suggests some connection between the precursor and the main event. For the time delay with respect to the main flare to match that observed in the 2019 episode, the peak of the ongoing flare would have to occur around March 2027. This would require it to either keep rising and reach very bright magnitudes, or to settle into a very long lasting plateau (Fig.~\ref{fig:rise_comparison}). Considering the available data, we interpret both options to be unlikely and favour the hypothesis of an earlier peak. 

Further indications of a relation between the precursors and the first flare are shown by the astrometric data. Both the flare and the precursor show an offset of $\sim$10 pc with the photometric centre and are at a similar position (Fig.~\ref{fig:gaia_astrometry}). The offset with the photocentre is significant and larger than the typical scales of AGN disks and tidal radii for TDEs, thus pointing to a secondary SMBH or a significant displacement of the primary SMBH. Nuclear star clusters are also found on such spatial scales \citep{2020A&ARv..28....4N}, raising the possibility that the flares are related to a supernova explosion of a star within such a cluster; however, the observed periodicity argues against this interpretation. In addition, similar displacements have been identified in other nuclear transients \citep{Stein_2026, Li_2026, 2023mfm_2, Majumdar2026, Guo2027} and in AGN \citep{Batcheldor_2010, Lena2014}. Astrometry of the new flare would test whether all flares share a position and help constrain the origin of the offset. Finally, the decays of the first and second flares show bumps (Fig.~\ref{fig:flares_compared}), apparently at the same epochs after peak, although the sparse sampling prevents a firm conclusion. Their origin remains unclear. We strongly encourage follow-up observations of this object.

\bibstyle{aa}
\bibliography{bibliography}

\begin{flushleft}
\small
\textit{Affiliations}\\[6pt]
\textsuperscript{1} Center for Astrophysics and Cosmology, University of Nova Gorica, Vipavska 11c, 5270 Ajdovščina, Slovenia.\\
\textsuperscript{2} Astronomical Observatory, University of Warsaw, Al. Ujazdowskie 4, 00-478 Warszawa, Poland.\\
\textsuperscript{3} Astrophysics Division, National Centre for Nuclear Research, Pasteura 7, 02-093 Warsaw, Poland.\\
\textsuperscript{4} National Observatory of Athens, IAASARS, Ioannou Metaxa and Vasileos Pavlou GR-15236 Athens, Greece.\\
\textsuperscript{5} Astronomical Observatory, Volgina 7, 11060 Belgrade, Serbia.\\
\textsuperscript{6} Department of Astronomy and Space Sciences, Faculty of Science, Istanbul University, 34119 Istanbul, Türkiye.\\
\textsuperscript{7} Istanbul University Observatory Research and Application Centre, 34119 Istanbul, Türkiye.\\
\textsuperscript{8} Silesian University of Technology, Akademicka 16, Gliwice, Poland.\\
\textsuperscript{9} Astronomical Observatory of the Jagiellonian University, Orla 171, 30-244 Cracow, Poland.
\end{flushleft}

\begin{acknowledgements}
This project has received funding from the European Union's Horizon Europe Research and Innovation programme ACME under grant agreement No 101131928 (2024-2028).
{\L}.W. acknowledges support from the Polish National Science Centre DAINA grant No 2024/52/L/ST9/00210. 
This research was supported by the Polish National Agency for Academic Exchange under the CLEVER, Strategic Partnership program BPI/PST/2024/1/00019
We acknowledge financial support by Slovenian Research and Innovation Agency through grant P1-0031. This article includes observations made made in the Two-meter Twin Telescope (TTT) at the Teide Observatory of the IAC, that Light Bridges operates on the Island of Tenerife, Canary Islands (Spain). The Observing Time Rights (DTO) used for this research were provided by Light Bridges, SL. 
A.J.P acknowledges access to the CDK 50-cm telescope part of SKYNET at the Astronomical Observatory of the Jagiellonian University in Cracow.
G.D. and M.S. acknowledge support by the Astronomical Station Vidojevica and the Ministry of Science, Technological Development and Innovation of the Republic of Serbia (MSTDIRS) through contract no. 451-03-33/2026-03/200002 made with Astronomical Observatory (Belgrade), by the EC through project BELISSIMA (call FP7-REGPOT-2010-5, No. 256772), the observing and financial grant support from the Institute of Astronomy and Rozhen NAO BAS through the bilateral SANU-BAN joint research project "Astrometric and astrophysical research of variable astronomical objects", and support by the SANU project F-187.
S.F acknowledges the IST40 as one of the observational facilities of Istanbul University Observatory, funded by the Istanbul University Scientific Research Projects Coordination Unit (projects BAP-3685 and FBG-2017-23943) and by the Presidency of Strategy and Budget of the Republic of Türkiye (project 2016K12137).
\end{acknowledgements}

\begin{appendix}
\nolinenumbers
\section{Methods}
\subsection{Observations} 
\label{app:observations}
Most of the photometry was obtained from the Black Hole Target and Observation Manager (BHTOM; \citealt{2024lsstWyrzykowski}), which collects the public survey light curves of a target and the follow-up observations of its own telescope network. For AT2021aeuk, these comprise ZTF \citep{2019PASP..131a8002B}, ATLAS \citep{2018PASP..130f4505T}, \textit{Swift}/UVOT \citep{2005SSRv..120...95R}, WISE \cite{2010AJ....140.1868W} and NEOWISE \citep{2014ApJ...792...30M}. We observed the 2026 flare with the 2\,m TTT telescope at the Teide Observatory and the Las Cumbres Observatory 1\,m telescopes in the $ugriz$ filters. The images were processed and calibrated against Gaia synthetic photometry with BHTOM. Additional observations obtained with smaller telescopes are excluded from this analysis, as differences in their instrumental setups may require further photometric calibration to ensure a consistent comparison.

\begin{figure}[h]
    \centering
    \includegraphics[width=\columnwidth]{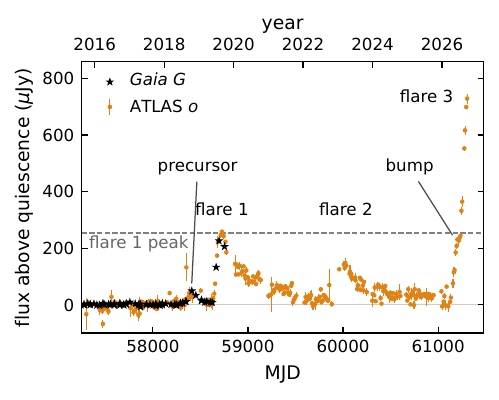}
    \caption{Flux above quiescence of AT~2021aeuk from 2016 to 2026, illustrating the naming adopted in this work. Flare~1 peaked in 2019 Aug, flare~2 in 2023 Feb, and flare~3 is the ongoing 2026 event. The precursor is the 2018 episode that preceded flare~1 (peak on 2018 Oct 15), and the bump is the feature on the rise of flare~3 (peak on 2026 Jun 1). Orange circles are ATLAS $o$ nightly medians in 10-day bins, after subtracting the median flux before 2018 Jul; five isolated outlier bins are omitted. Black stars are \textit{Gaia} $G$ epochs, with their own pre-flare median subtracted and not rescaled to the $o$ band. The dashed line marks the peak level of flare~1.}
    \label{fig:naming}
\end{figure}
We also obtained forced photometry on difference images from the ZTF forced-photometry service \citep{2023arXiv230516279M} and the ATLAS forced-photometry server \citep{2021TNSAN...7....1S}. For ZTF ($g$, $r$, $i$, 2018 March to 2025 October), we kept epochs that pass the recommended quality cuts. The ATLAS $c$ and $o$ difference fluxes (2016 February to 2026 October) were averaged per night with inverse-variance weights. The ATLAS reference images changed in the 2019-2020 seasonal gap and the newer ones contain flare light, so later epochs were scaled with a constant offset ($-172$ and $-144\,\mu$Jy in $c$ and $o$, respectively), %derived from nights shared with ZTF $g$ and $r$. 
All forced-photometry fluxes are given relative to the quiescent level between 2025 May and 2026 April, before the onset of the 2026 flare.

\textit{Gaia} DR4 \citep{2026arXiv261206191G} provides 85 $G$-band epoch fluxes, 118 epoch BP/RP (XP) spectra and the along-scan (AL) centroids of every transit for source \texttt{Gaia DR4 1381927103541686784}, between 2014 September and 2020 January. These cover the 2018 precursor and the 2019 flare.

SPHEREx \citep{2026ApJ...999..139B} observed the field in 2025 July-August, 2026 January-February and 2026 July-September. We extracted the 0.75--5\,$\mu$m spectral energy distribution from the 463 frames with the SPHEREx Data Explorer at IRSA\footnote{\url{https://irsa.ipac.caltech.edu/applications/spherex/}} and kept only the measurements with no quality flag set other than \texttt{bit 21}. Each frame gives the flux in one narrow band, so for the mid-infrared light curve we took the inverse-variance weighted mean, per visit, of the clean measurements within 0.15\,$\mu$m of the effective wavelengths of W1 (3.37\,$\mu$m) and W2 (4.62\,$\mu$m), without converting them to the WISE bandpasses.

\textit{Swift} observed the source 115 times between 2018 July and 2026 November (target ID \texttt{00049502}). We extracted XRT \citep{2005SSRv..120..165B} spectra of each observation with the UKSSDC on-line tools \citep{2009MNRAS.397.1177E} and fitted an absorbed power law where the counts allowed.

\begin{figure*}[!t]
    \centering
    \includegraphics[width=0.49\textwidth]{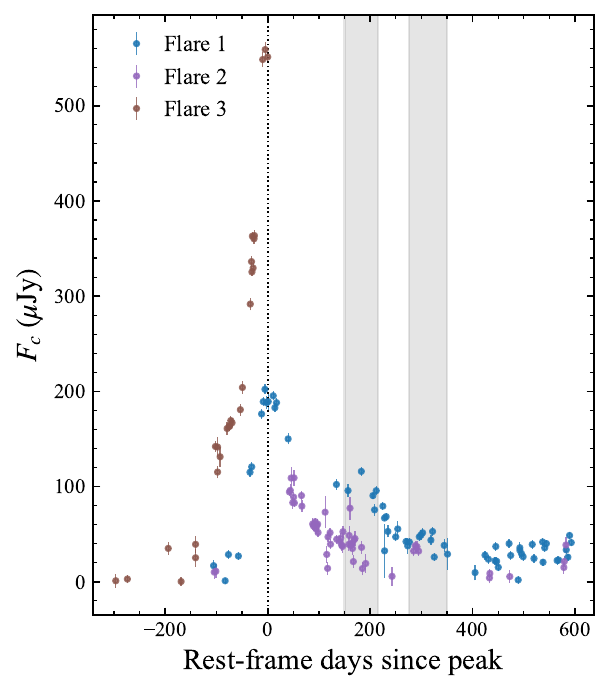}%
    \hfill
    \includegraphics[width=0.49\textwidth]{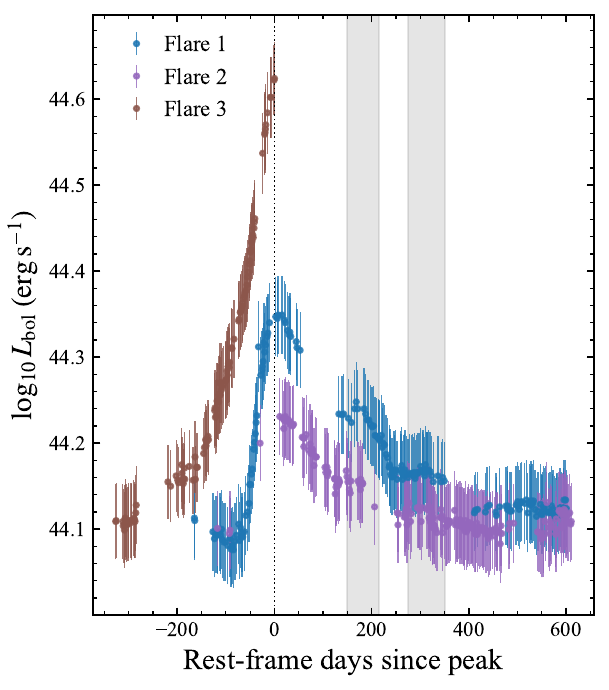}
    \caption{\textit{Left:} Comparison of the three flares, aligned at their respective peaks, using host-subtracted ATLAS $c$-band data.
    \textit{Right:} Comparison of the three flares in the pseudobolometric light curve, aligned at their respective peaks. The shaded regions highlight the bumps in the decay observed in flares 1 and two. These seem to be aligned at the same stages after peak. Photometric follow-up of the decay of the third flare could reveal similar features.}
    \label{fig:flares_compared}
\end{figure*}

\subsection{Data and modeling}
\label{sec:modeling}
All magnitudes were corrected for Galactic extinction using
E(B$-$V) = 0.0122 mag at the source position (\citealt{Schlafly}, a
recalibration of the \citealt{schlegel} dust maps, retrieved from
IRSA\footnote{\url{https://irsa.ipac.caltech.edu/applications/DUST/}.}),
assuming a \cite{Fitzpatrick_1999} extinction law with R$_{\mathrm{V}}$ = 3.1.
From the ZTF, ATLAS, LCO and TTT $gri$--$oc$ photometry we built a
pseudo-bolometric light curve with Superbol \citep{Superbol}. Since only
optical data are used, the resulting temperatures and radii are not
physically meaningful. We use the pseudo-bolometric light curve only to trace the overall
evolution of the flares as it does not fully capture the precursor and the
bumps in the decay (Sect.~\ref{sec:precursors}).

We modeled $\log_{10} L_{\rm bol}$ as a constant quiescent level plus three
flares. For flare $i$, the luminosity above the baseline is
\begin{equation}
L_i(t) =
\begin{cases}
A_i \exp\!\left[-\dfrac{(t-t_{p,i})^2}{2\sigma_i^2}\right], & t < t_{p,i},\\[2ex]
A_i \left[1 + \dfrac{t-t_{p,i}}{\Delta_i}\right]^{-\alpha_i}, & t \ge t_{p,i},
\end{cases}
\end{equation}
where $t_{p,i}$ is the peak time, $A_i$ the peak luminosity above the
baseline, $\sigma_i$ the rise width, $\alpha_i$ the decay index, and
$\Delta_i$ a softening time, which makes the decay equivalent to a power law
measured from an onset time $t_0 = t_{p,i} - \Delta_i$. The decay index is
degenerate with $\Delta_i$, so its uncertainties are large.

All parameters of flares 1 and 2 were free and independent. Because only the
rise of flare 3 is observed, its decay was not fitted, and we considered two
assumptions for its peak: (i) the peak occurs at the last observation
(MJD~61333), or (ii) it falls within the following 50 days. % CHECK 61305 vs 61333
The components were summed in linear luminosity and compared with the data in
$\log_{10} L$, using a Gaussian likelihood in which a jitter term is added in
quadrature to the measurement errors. We adopted uniform priors on $t_p$ and
$\alpha$, and log-uniform priors on $A$, $\sigma$, $\Delta$ and the jitter. We
first found the maximum-likelihood solution and then sampled the posterior with
the nested sampler \texttt{dynesty} \citep{Speagle2020} using 1000 live points.

Peak spacings (recurrence times) and rise times were computed from the
posterior samples and converted to the rest frame. Following \citet{Bao2024}
and \citet{Yao_2023}, the rise time is the time from half of the peak excess
luminosity to the peak. The rise slope is $A_i$, in units of
$10^{44}\,\mathrm{erg\,s^{-1}}$, divided by the rest-frame rise time in days.
We quote posterior medians with 16th--84th percentile uncertainties
(Table~\ref{tab:timescales}). 

\subsection{Precursor modeling}
\label{sec:precursor_modeling}
We modeled the precursor and the first flare jointly in \textit{Gaia} $G$,
ATLAS $co$ and ZTF $gr$, after subtracting from each band its median flux
before July 2018 (the quiescent level). The precursor is described by a
Gaussian with independent rise and decay widths, and the flare by a Gaussian
rise and a power-law decay \citep{Sun_et_al}. The time profiles are shared by
all bands, while the amplitudes are free in each band. Uncertainties are the
16th and 84th percentiles from bootstrap resampling and do not include the
stochastic variability of the AGN. Models were compared using the Bayesian
information criterion (BIC); we compared the asymmetric precursor with a
symmetric Gaussian. To test the dependence on the quiescent level, we repeated
the fits using the 2024--2025 fluxes as quiescence. The FWHM and the
decay-to-rise ratio were measured between the half-maximum points, and time
delays were converted to the rest frame by dividing by $(1+z)$.

For the third flare, we fitted its rise in the ATLAS $o$ and $c$ bands with
(i) a single Gaussian rise and (ii) a Gaussian rise plus a Gaussian bump, and compared them with the BIC. The model preference for the Gaussian bump increases when only data from 2025 are taken as the quiescent level.

\subsection{Gaia astrometry}
\label{app:astrometry}

If the flare comes from a point displaced by $\boldsymbol{d}=(d_{\alpha*},d_\delta)$ from the quiescent photocentre, the photocentre of transit (observation) $i$ moves by $f_i\,\boldsymbol{d}$, where $f_i=1-F_0/F_i$ is the flaring fraction of the $G$-band flux $F_i$ and $F_0$ is the pre-flare flux. Combining the flux-weighted photocentre shift used in varstrometry \citep{2020ApJ...888...73H} with the along-scan (AL) projection of the \textit{Gaia} astrometric model \citep{2012A&A...538A..78L}, the AL centroid of transit $i$ is
\begin{equation}
  \eta_i = \Delta\alpha*\sin\theta_i + \Delta\delta\cos\theta_i + \varpi\,p_i
          + f_i\left(d_{\alpha*}\sin\theta_i + d_\delta\cos\theta_i\right)
  \label{eq:astrometry}
\end{equation}
where $\theta_i$ is the scan position angle, $p_i$ the AL parallax factor, and $(\Delta\alpha*,\Delta\delta,\varpi)$ the residual position and parallax of the quiescent photocentre. For each of 81 transits, we took the error-weighted mean of the AL CCD centroids used by the astrometric solution and added the source excess noise in quadrature. We solved Eq. (\ref{eq:astrometry}) by weighted least squares and measured the significance by refitting 5000 times with the $f_i$ randomly permuted among transits, which keeps the scan geometry and the errors and removes only the link between brightness and position. 

\section{Timescales, colour evolution and precursors}
\begin{figure*}
    \centering
    \includegraphics[width=\textwidth]{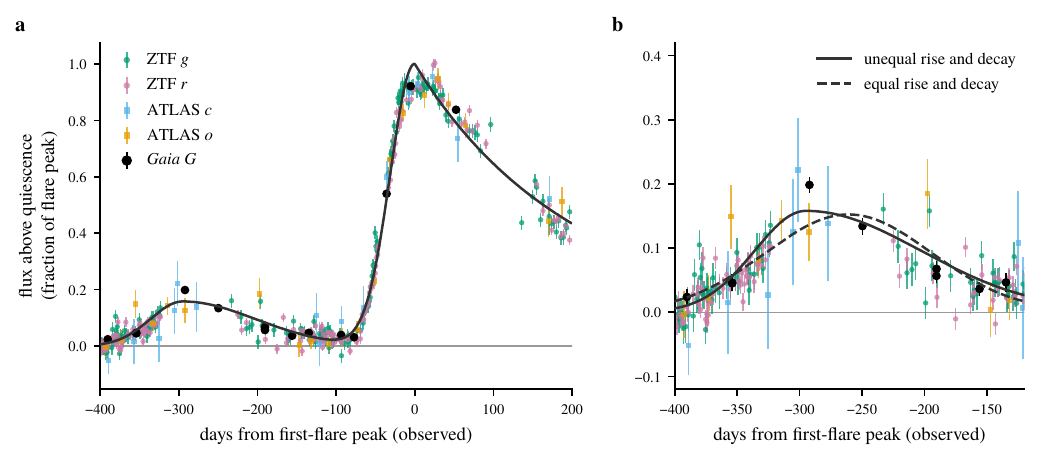}
    \caption{Precursor and first flare of AT~2021aeuk. (a) Flux above quiescence in \textit{Gaia} $G$ (large black circles), ATLAS $c$ (light blue squares) and $o$ (orange squares) in 20-day bins, and ZTF $g$ (green circles) and $r$ (pink circles) as nightly medians, each normalised by the fitted flare amplitude in that band, as a function of observer-frame days from the flare peak. The line shows the joint fit with a precursor of independent rise and decay widths, drawn with the $G$-band amplitudes. (b) Zoom on the precursor, comparing the fit with independent widths (solid) and with a symmetric precursor (dashed). The quiescent level of each band is its median flux before July 2018.}
    \label{fig:precursor2019}
\end{figure*}

\begin{figure}

        \includegraphics[height=7cm]{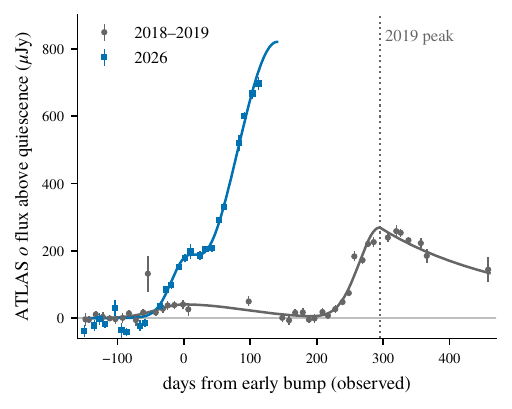}
        \caption{ATLAS $o$ flux above quiescence for the 2018--2019 episode (grey circles) and the 2026 flare (blue squares) in 10-day bins, as a function of observer-frame days from the early bump of each episode (the fitted 2018 precursor peak and the fitted 2026 bump peak). Lines show the joint precursor and flare fit for 2018--2019 and the Gaussian rise plus Gaussian bump fit for 2026, with the main peak constrained to occur after MJD 61333. The dotted line marks the peak of the 2019 flare.}
        \label{fig:rise_comparison}
\end{figure}

Figure~\ref{fig:precursor2019} shows the precursor and the
first flare of AT~2021aeuk, with the joint fit to both.
Figure~\ref{fig:rise_comparison} compares the 2018--2019
episode with the 2026 flare, aligned on their early bumps.

\begin{figure*}[!t]
    \centering
    \includegraphics[width=0.595\textwidth]{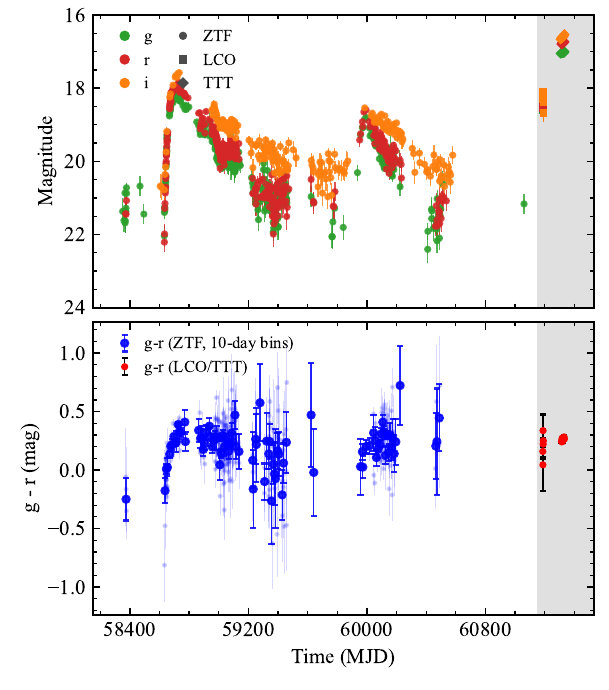}
    \hfill
    \includegraphics[width=0.395\textwidth]{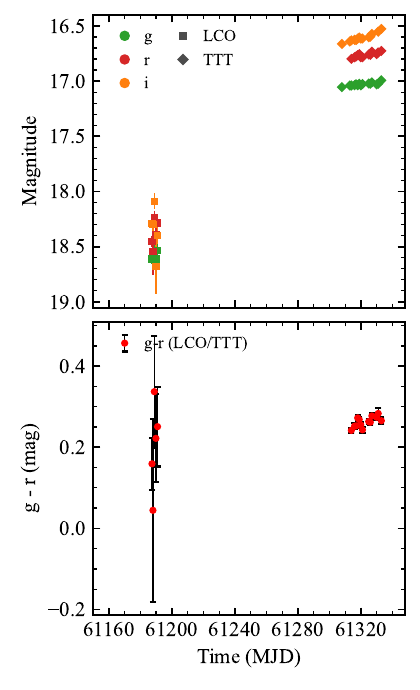}
    \caption{\textit{Left:} Measured g and r lightcurves (top) and g-r colour (bottom) from ZTF forced photometry and host-subtracted observations with LCO/TTT during the third flare (shaded region).
    \textit{Right:} Zoomed-in observations in g, r and i bands by LCO/TTT. The r and especially i band appear to rise more steeply than the g band, thus resulting in a reddening of the g-r colour. This behaviour is also seen in the other two flares.}
    \label{fig:g-r colour}
\end{figure*}

\begin{table*}[h!]
\caption{Timescales and shape parameters of the three flares.}
\label{tab:timescales}
\centering
\renewcommand{\arraystretch}{1.4}
\begin{tabular*}{\textwidth}{@{\extracolsep{\fill}} l c c c c}
\hline\hline
Parameter & Flare 1 & Flare 2 & Flare 3\tablefootmark{a} & Flare 3\tablefootmark{b} \\
\hline
$\Delta T$ (d)\tablefootmark{c} & \ldots & $1054.3^{+29.8}_{-24.4}$ & $1111.1^{+23.8}_{-30.2}$ & $1076.0^{+23.2}_{-29.8}$ \\
$T_{\rm rise}$ (d) & $29.9^{+4.2}_{-4.0}$ & $37.7^{+29.0}_{-21.0}$ & $107.7^{+3.7}_{-4.0}$ & $92.54^{+2.8}_{-3.0}$ \\
$\alpha$ & $4.0^{+1.2}_{-1.3}$ & $2.6^{+2.0}_{-1.3}$ & \ldots & \ldots \\
Rising slope\tablefootmark{d} & $0.036^{+0.006}_{-0.005}$ & $0.014^{+0.024}_{-0.007}$ & $0.028^{+0.004}_{-0.004}$ & $0.032^{+0.005}_{-0.004}$ \\
\hline
\end{tabular*}
\tablefoot{Values are posterior medians with 16th--84th percentile uncertainties. Timescales are given in the rest frame.
\tablefoottext{a}{Peak time allowed up to 50~d (observed frame) after the last observation.}
\tablefoottext{b}{Peak fixed at the last observation (MJD~61333).}
\tablefoottext{c}{Time elapsed since the peak of the previous flare.}
\tablefoottext{d}{Peak luminosity above the baseline divided by $T_{\rm rise}$, in units of $10^{44}~\mathrm{erg\,s^{-1}\,d^{-1}}$.}
}
\end{table*}

\begin{figure*}
    \centering
    \includegraphics[width=\textwidth]{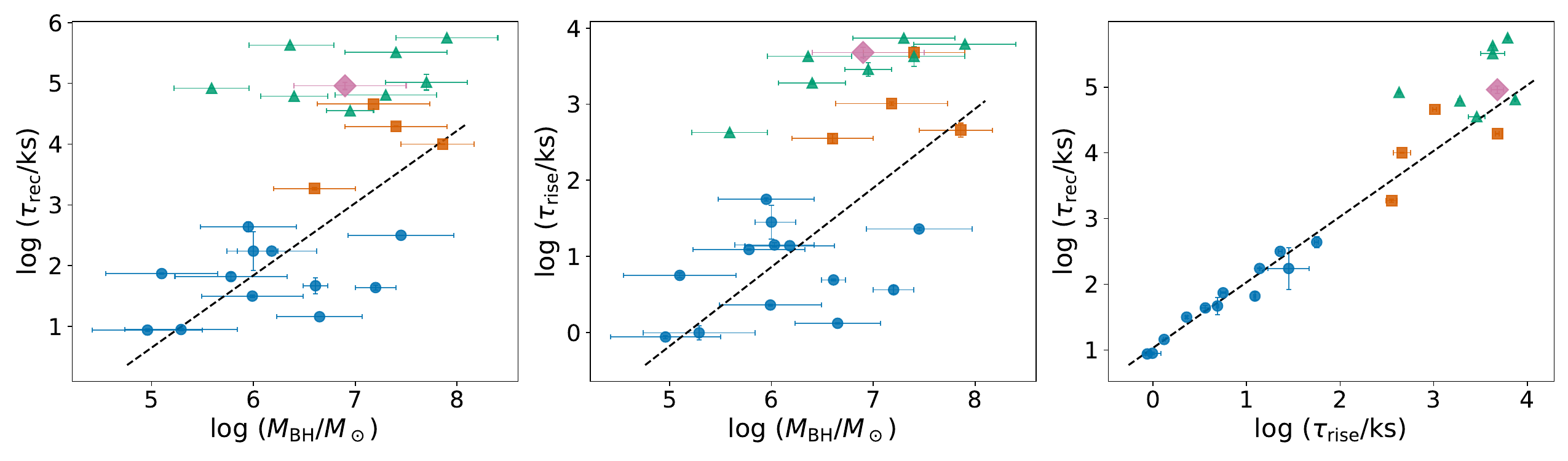}
    \caption{Following the comparison presented in Figures 1 and 2 of \cite{Huang2026}, we place our derived parameters for AT~2021aeuk in the context of other repeating nuclear transients. The different classes are distinguished by colour: repeating TDE candidates (green), quasi-periodic eruptions (QPEs; blue), and repeating nuclear transients (RNTs; orange), while AT~2021aeuk is highlighted in purple. The left panel shows the recurrence time as a function of black hole mass, the central panel shows the rise time as a function of black hole mass, and the right panel compares recurrence and rise times. The dashed lines represent the scaling relations they obtained through Bayesian linear regression.}
    \label{fig:recurrence_relations}
\end{figure*}


\end{appendix}

\end{document}